\documentclass[aps,physrev,reprint,superscriptaddress]{revtex4-2}
\usepackage[english]{babel}
\usepackage{graphicx}
\usepackage{mathptmx}
\usepackage{etoolbox}
\usepackage{braket}
\usepackage[T1]{fontenc}
\usepackage{float}

\usepackage{xspace} 
\usepackage{siunitx} 
\usepackage{color}

\newcommand{\offset}[0]{$\mathrm{Q}_\mathrm{0}$\xspace}
\newcommand{\deltaoffset}[0]{$\Delta \mathrm{Q}_\mathrm{0}$\xspace}
\newcommand{\absdeltaoffset}[0]{$\overline{|\Delta \mathrm{Q}_0|}$\xspace}
\newcommand{\posdeltaoffset}[0]{$\Delta \mathrm{Q}_\mathrm{0} > 0$\xspace}
\newcommand{\negdeltaoffset}[0]{$\Delta \mathrm{Q}_\mathrm{0} < 0$\xspace}
\newcommand{\affUW}[0]{Department of Physics, University of Wisconsin-Madison, Madison, WI 53706, USA}
\newcommand{\affBerk}[0]{Department of Physics, University of California, Berkeley, CA 94720, USA}
\newcommand{\affIntel}[0]{Intel Corp., Hillsboro, OR, USA }

\begin{document}

\title{\textbf{Correlated offset charge jumps in Si/SiGe quantum dots}}

\author{Brighton X. Coe}
\affiliation{\affUW}
\author{M.A. Wolfe}
\affiliation{\affUW}
\author{Owen M. Eskandari}
\affiliation{\affUW}
\author{Jared Benson}
\affiliation{\affUW}
\author{Tyler Kovach}
\affiliation{\affUW}
\author{J. Reily}
\affiliation{\affUW}
\author{A. R. Huffman}
\affiliation{\affUW}
\author{H. Ekmel Ercan}
\affiliation{\affIntel}
\author{J. Corrigan}
\affiliation{\affIntel}
\author{Mark Friesen}
\affiliation{\affUW}
\author{Shimon Kolkowitz}
\affiliation{\affBerk}
\author{M. A. Eriksson}
\affiliation{\affUW}
\email{maeriksson@wisc.edu}

\date{\today}

\begin{abstract}
We report correlated jumps in the offset charges of closely spaced Si/SiGe quantum dots. We use a fiber optic feedthrough in a cryogenic refrigerator to apply laser pulses to the backside of the host silicon substrate. These bursts of 1.6 eV optical photons deposit energy in the substrate and generate free charges, simulating the effects of background environmental radiation, which has recently been found to cause correlated errors in superconducting qubits on silicon substrates. We track multiple offset charge jumps from a series of photon bursts by using active feedback to sit on the sides of quantum dot Coulomb blockade peaks. We find that photon absorption in the substrate results in discrete jumps in the offset charge, indicating that freed charges can become trapped nearby the dots.  By monitoring two Coulomb charge sensors simultaneously, we show that a fraction of these trapping events result in correlated offset charge jumps on both quantum dots. Numerical simulations are consistent with a significant fraction of the charge jumps arising from trapping of individual electrons at the top semiconductor-to-oxide interface. 
\end{abstract}

\maketitle

\section{Introduction}
Qubits based on silicon substrates are widely seen as a promising platform for quantum computation due to their compatibility with semiconductor fabrication processes \cite{gonzalez-zalba_scaling_2021, van_damme_advanced_2024}. It is generally accepted that useful quantum computation demands fault-tolerant operations, which in turn require quantum error correction \cite{preskill_reliable_1998, breuckmann_quantum_2021}. Essentially all quantum error correcting codes, including the surface code \cite{fowler_surface_2012} and non-local qLDPC codes \cite{breuckmann_quantum_2021}, rely on the underlying assumption that qubit errors occur independently, and these codes will break down in the presence of even very low rates of spatially correlated errors impacting many qubits simultaneously. Recent experiments on superconducting qubits fabricated on silicon substrates have shown that energy deposited by environmental radiation into the substrate can cause correlated errors among spatially separated qubits \cite{vepsalainen_impact_2020, wilen_correlated_2021, li_cosmic-ray-induced_2025, harrington_synchronous_2025}. There have been several recent theoretical and experimental efforts to mitigate these effects in superconducting qubits, including shielding and qubit design modifications \cite{henriques_phonon_2019, karatsu_mitigation_2019, cardani_reducing_2021, mcewen_resisting_2024, li_cosmic-ray-induced_2025, harrington_synchronous_2025}. For other solid-state qubits, such as quantum dot qubits on Si/SiGe heterostructures, there are few works to date focused on correlated errors caused by background radiation. Instead, focus has been directed towards prominent internal sources of correlated errors, such as two-level fluctuators and magnetic field drifts \cite{yoneda_noise-correlation_2023, rojas-arias_spatial_2023,capannelli_tracking_2025, rojas-arias_scaling_2026}.

\begin{figure}[!b]
\includegraphics[width=\columnwidth]{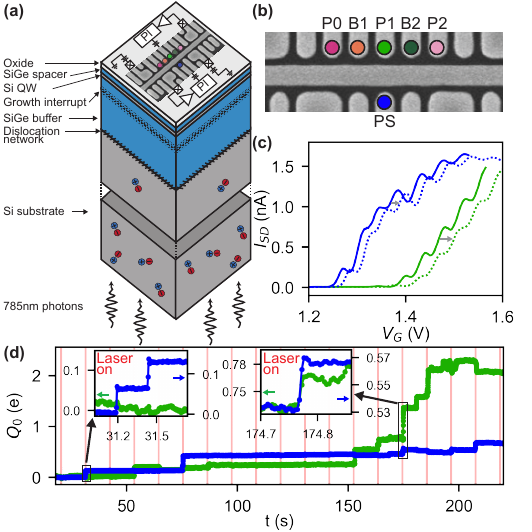}
\caption{\label{fig:fig1} (a) Schematic of the Si/SiGe quantum dot device stack denoting the location of incident light radiation on the backside of the silicon substrate. The room temperature proportional-integral (PI) feedback loop measurement circuit is illustrated at the top of the heterostructure along with relevant ohmic contacts. (b) A scanning electron microscope image of an Intel Tunnel Falls Si/SiGe triple quantum-dot device. Labels and colored circles indicate the different positions that a quantum dot is formed. (c) Coulomb blockade oscillations for dots formed under P1 (green) and PS (blue) before (solid) and after (dashed) backside illumination of the Si substrate. The voltage needed to maintain a constant $I_{SD}$ for both dots shift towards positive voltages (indicating negative charge accumulation), indicated by the gray arrows. (d) Measurement tracking the offset charge \offset as a function of laser pulses (red vertical lines) for P1 (green) and PS (blue). (Inset, left) Two jumps on PS during a laser pulse with no correlated jump on P1. (Inset, right) A correlated jump during a laser pulse occurring on both P1 and PS.}
\end{figure}

In Si/SiGe quantum dots, several of the qubit parameters are set by the applied gate voltages and can be changed \textit{in-situ}. Gate voltages are carefully calibrated \cite{ zwanenburg_silicon_2013, zwolak_colloquium_2023, burkard_semiconductor_2023}, and charge trapping near dots acts as a change in the electrostatic environment. If controlled intentionally, the amount of charge trapped near the dot can be leveraged to achieve desirable operating conditions such as more uniform operating voltages \cite{meyer_single-electron_2023, wolfe_control_2024, ferrero_noise_2024,massai_impact_2024,benson_individually_2026}. In contrast, sudden shifts resulting from charge trapping will manifest as apparent device instability or charge noise and require mitigation~\cite{connors_low-frequency_2019, struck_low-frequency_2020, connors_charge-noise_2022}. As Si/SiGe qubit arrays increase in size and occupy a larger on-chip footprint \cite{philips_universal_2022, neyens_probing_2024, xue_sisige_2024,george_12-spin-qubit_2025, abraham_digitally_2026}, the cross section available for radiation to deposit energy and generate mobile charge carriers capable of trapping near one or more qubits in the array will increase. Therefore, it is of great interest to understand how free charges that are generated in the substrate, the largest volume and most likely location for energy from radiation to be deposited, affect the operation of Si/SiGe quantum dot qubits, and whether or not these radiation impacts can induce correlated shifts across multiple qubits. 

Here we investigate the effects of charge trapping events in a Si/SiGe triple dot qubit device by generating electron-hole pairs deep in the substrate far away from the quantum dots. We track the change in the local charge environment in an Intel Tunnel Falls device \cite{neyens_probing_2024, george_12-spin-qubit_2025} induced by the absorption of above bandgap light radiation absorbed on the backside of the underlying Si substrate.  We observe charge trapping near the quantum dots, and in a fraction of cases this charge trapping induces correlated offset charge jumps on pairs of quantum dots. We present experimental and theoretical results indicating that these jumps are consistent with the interpretation of single charge trapping events at the semiconductor-oxide interface. The magnitude of the offset charge jumps is large enough that they would result in a significant shift in a qubit's gate voltage operating point. 

\section{Methods}

Fig.~\ref{fig:fig1}(a) shows the device stack and relevant interfaces of the Si/SiGe heterostructure that hosts the quantum dots. Radiation is applied to the Si substrate via a room temperature \qty{785}{\nm} laser connected via a fiber optic aimed at the backside of the \qty{3.1}{\K} silicon wafer. Two dots are tuned at a time, with one dot in the bottom sensor channel and one dot variably chosen from the top qubit channel as shown in Fig.~\ref{fig:fig1}(b) to be used as charge sensors. We configure the gate voltages for each dot to perform charge sensing on the flank of a Coulomb blockade oscillation. Changes in the offset charge \offset \cite{m_d_stewart_stability_2016} arising from charge trapping events or charge rearrangement nearby the dot result in shifts in the Coulomb blockade peaks, as demonstrated in Fig.~\ref{fig:fig1}(c). A proportional-integral (PI) feedback loop \cite{nakajima_real-time_2021} is implemented on each dot to track the shift caused by the photo-injected charge by compensating the voltage of the plunger gate directly above the dot.  Voltage adjustments are converted to changes in offset charge in units of the electron charge $e$ by using the Coulomb peak spacing for each dot. The voltage adjustments to maintain a constant signal are then tracked as light illuminates the back of the sample for a duration of \qty{1}{\second}, depositing approximately \num{e13} photons into the substrate at the times indicated by the red vertical lines in Fig.~\ref{fig:fig1}(d); there are \qty{10}{\s}-duration dark periods between each light pulse. A substantial majority of the photoexcited electron-hole pairs recombine within the first few hundred microns of the \SI{780}{\micro \meter} thick silicon substrate \cite{bowden_determining_2007}. Electron-hole pairs induced by background radiation can be excited throughout the sample; here, we generate a very large number of such pairs very near the back surface so that a small number propagate to the top of the sample and the Si/SiGe heterostructure \cite{schaffler_high-mobility_1997}. As we show below, this method yields insights into the effects of few-to-single charge trapping events caused by photo-injected charge.

\begin{figure}\includegraphics{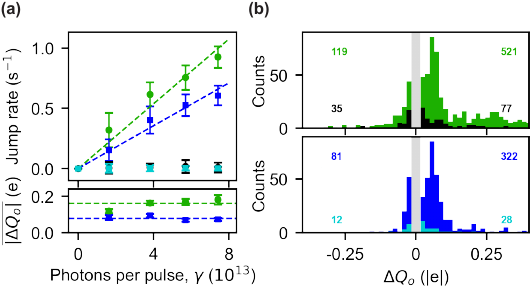}
\caption{\label{fig:fig2} (a) Upper panel: measured jump rate for the qubit channel dot P1 (circles, green) and the sensor channel dot PS (squares, blue) as a function of the number of photons per pulse hitting the back of the sample, $\gamma$. The black circle and teal square points indicate the jump rate measured during the 10 seconds in-between pulses in the dark for P1 and PS respectively. Lower panel: The average of the absolute value of the offset charge jump heights \absdeltaoffset. The jump rate increases with increasing laser intensity during the pulse of light; the magnitude of the jump height remains constant with increasing light intensity. (b) Measured offset charge jump height \deltaoffset distribution during the laser pulse. The center gray bar denotes the minimum \deltaoffset that can be measured. Colored number labels indicate the total number of positive and negative jumps measured during (green, blue) and in-between (black, teal) light pulses.}
\end{figure} 

\begin{figure*}
\includegraphics[width=\textwidth]{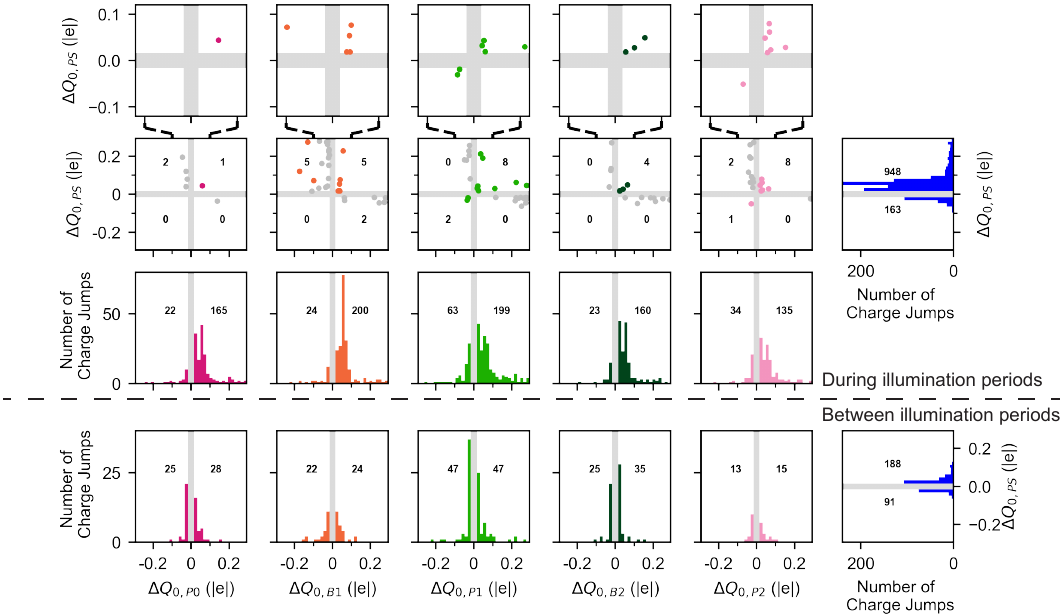}
\caption{\label{fig:fig4} Measured \deltaoffset for each combination of dot pairs that jumped simultaneously. The third row of histograms are jumps measured during the 1 second illumination period, while the fourth row are jumps during the 10 second dark period in-between pulses. Number labels above each histogram indicate the total number of positive and negative jumps measured. Correlated jumps between pairs during the illumination period are shown as colored circles, with cross-talk events shown as gray circles. Number labels in each quadrant exclude correlated events identified as cross-talk events. The top row is a zoom in with cross-talk events excluded. The center gray bar denotes the minimum \deltaoffset that can be measured. }
\end{figure*} 

Fig.~\ref{fig:fig2}(a) reports the measured jump rate per second as a function of increasing backside laser intensity for the P1/PS dot pair. As the intensity of the laser pulses is increased, the rate of measured offset charge jumps during the \qty{1}{\s} illumination period increases linearly, consistent with the expected number of electron-hole pairs generated per pulse. The jump rate for each dot fits well to a straight line with zero intercept, and the fit yields a slope of 0.13 (0.08) $s^{-1}\gamma^{-1} 10^{-13}$ for the P1 (PS) dot. From repeated measurements, we find that the quantum dot formed in the top row (P1) consistently has a larger jump rate compared to the dot in the bottom row (PS).  We note that each dot is different in how it is electrostatically defined: P1 uses extended reservoirs formed by nearby finger gates, while PS is closer in proximity to the large reservoir gates, potentially resulting in increased screening from nearby charge trapping. In the \qty{10}{\s} dark periods between pulses the jump rate is much lower but not precisely zero, suggesting that nearby charges may occasionally rearrange in the dark after being trapped, a point we return to below. The extracted offset jump heights \deltaoffset for all laser intensities while the laser is on are shown for each dot in Fig.~\ref{fig:fig2}(b). A detailed discussion of the jump detection and analysis methods can be found in the appendix. The lower panel of Fig.~\ref{fig:fig2}(a) shows the mean of the absolute value of the offset charge jump heights \absdeltaoffset as the number of photons per pulse increases. With increasing laser intensity, we observe that \absdeltaoffset for P1 (PS) averages \qty{0.17}{\elementarycharge} (\qty{0.082}{\elementarycharge}), and the extracted \deltaoffset are all independent of the number of electron-hole pairs generated per pulse. The increase in jump rate therefore appears to arise from an increase in the rate of \emph{single} charge trapping events, and the likelihood is low of a charge jump arising from multiple simultaneous trapping events. After many offset charge jumps---which tend on average to be positive, as is visible in Fig.~\ref{fig:fig2}(b)---and the corresponding feedback corrections to the gate voltages, the quantum dot eventually becomes difficult to tune as a charge sensor.  For this reason, we thermally cycle the device after the operating voltage shifts by a total of \qty{600}{\milli\volt}, which is effective in restoring the original operating voltage regime prior to backside illumination. 

\section{Simultaneous offset charge jumps}

\begin{figure*}
\includegraphics[width=\textwidth]{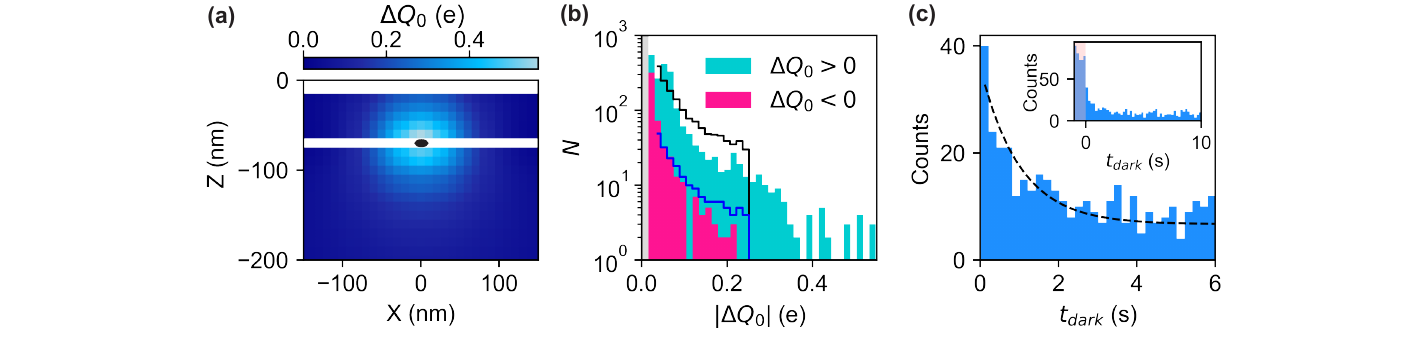}
\caption{\label{fig:fig3} (a) Poisson simulation results showing the offset charge \deltaoffset induced on a quantum dot (black dot at X = \qty{0}{\nano\meter}) by a single electron placed at each X-Z position for Y=0. The white stripe at Z = \qty{0}{\nano\meter} is the location of the gate oxide interface and the lower white stripe at Z = \qty{-70}{\nano\meter} is the silicon quantum well. (b) Measured \deltaoffset distributions for all dot positions at a single laser power separated by \posdeltaoffset (teal) and \negdeltaoffset (pink). The distribution from simulation at the semiconductor-oxide interface is shown in black (blue) for \posdeltaoffset (\negdeltaoffset) and is scaled based on the ratio of positive/negative \deltaoffset events observed in experiment. The gray bar denotes the minimum \deltaoffset that can be measured. (c) Measured jump times for all dots with respect to when the laser is turned off. An exponential decay (black dashed line) is fit to the region when the light is off. (Inset) Same data as (c) but showing the entire dark period of 10 seconds in addition to when the laser is on (pink region).
}
\end{figure*}

Figure~\ref{fig:fig4} presents \deltaoffset histograms for all permutations of two dot pairs possible in the triple dot device. We form five total combinations (P0:PS, B1:PS, P1:PS, B2:PS, P2:PS) by utilizing both plunger and barrier gates for dot formation. We define a correlated jump as being a jump on both dots that occurs within an allowance window due to the measurement bandwidth of \SI{250}{\hertz} and the corresponding uncertainty in the determination of the timing of each jump. The width of this window is chosen by performing an autocorrelation between each dot's time series data and finding where the rate of correlations sharply changes, resulting in an allowance window of \qty{20}{\milli\second} (see Appendix~\ref{timingwindow} for details). We find that there is cross-talk between both feedback loops for large jumps on one dot. The gates defining each dot have a mutual capacitance, resulting in the voltage applied to one being applied to the other at a reduced fraction, typically 5-10\% of the original amplitude. For very asymmetric jumps, this results in a small false \negdeltaoffset jump being detected when a large \deltaoffset occurs. We identify and exclude anti-correlated jumps due to cross-talk by tagging all jumps that lie along a line with slope equal to the cross-talk value in the upper left and bottom right quadrants. Jumps landing on this line within an uncertainty window are colored gray in the second row of scatter plots of Fig.~\ref{fig:fig4}. We hypothesize that the remaining 11 anti-correlated jumps that do not match this cross-talk signature arise from charge rearrangement, i.e., an electron/hole that is trapped nearby a dot moves to a new site that is closer to one dot and further from the other.

We interpret correlated jumps found within the top right and bottom left quadrants as being due to a single charge trapping nearby to both dots. The majority of these correlated jumps are not 1:1 in height, consistent with the interpretation that the charges are trapped at a nearby interface. If the correlated jump heights were found to be 1:1, this would instead be consistent with charge(s) trapping at an interface/region farther away (such as in the dislocation network \cite{schaffler_high-mobility_1997}), causing a nearly symmetric global shift in \offset for closely spaced dots. The observed simultaneous jumps result in the two dots experiencing an asymmetric shift in their operating point, and depending on the details of the qubit modality, this may cause one dot to have a large enough shift to require retuning while leaving the other within tolerance for continued operation. We find an average fraction of 1.4\% of measured \posdeltaoffset during the \qty{1}{\second} illumination period results in correlated jumps between two dot pairs at our \qty{0.016}{\elementarycharge} sensitivity level, with very few (3) occurring in the \qty{10}{\second} dark periods. At the mK temperatures that Si/SiGe quantum dot qubits are typically operated at, the sensitivity to smaller \deltaoffset will increase due to Coulomb blockade peaks sharpening, and may result in a larger percentage of correlated jumps being detected.

\section{Comparison with simulation}

Fig.~\ref{fig:fig3}(a) presents results from a Poisson simulation showing the \deltaoffset induced on a dot formed in the quantum well, with each pixel representing the \deltaoffset measured by the dot from a single electron being placed at that position. At any given Z position, we find that the largest induced \deltaoffset is directly above or below the dot and quickly falls off as the electron is moved laterally. We note that each value of \deltaoffset is not unique and there are several positions that yield the same value, however, the distribution of jumps at one slice in Z is unique and can yield useful insights into likely interfaces charge can trap at. We take two slices (horizontally across the qubit channel and vertically across both channels), then interpolate \deltaoffset for all X-Y positions around the dot and generate a probability distribution for \deltaoffset. The distribution is normalized and scaled based on the fraction of \posdeltaoffset to \negdeltaoffset observed in experiment, and then overlaid with the experimental distribution shown in Fig.~\ref{fig:fig3}(b), with the black (blue) line for \posdeltaoffset (\negdeltaoffset) at the semiconductor-oxide interface. Jumps smaller than \qty{0.029}{\elementarycharge} are excluded from the fit comparison due to the finite range in X-Y of the simulation. Using the simulated distribution from this interface, which is known to be a common trapping location from literature \cite{ahn_oxidation-induced_1999, wolfe_control_2024, massai_impact_2024, meyer_single-electron_2023, benson_individually_2026, walelign_extracting_2026}, we observe that 94\% of experimental jumps for all dot combination measurements fit within this distribution, which has no tunable parameters and is solely based on electrostatics. We note that the model undercounts small \deltaoffset values and over counts larger \deltaoffset values. We speculate that this discrepancy may arise from charge rearrangement: charge that is initially trapped in an unstable location may later shift to a different trapping site and cause a much smaller \deltaoffset jump than would be detected from the initial trapping (see Fig.~\ref{fig:fig3}(c) discussion below). The 6\% of jumps that are too large to be caused by single charges trapping at this interface could be due to multiple charge trapping events occurring within the bandwidth of the feedback loop on rare occasions, or due to defects closer to the quantum well.

We find that the experimental distribution of \deltaoffset is asymmetric: there is an excess of \posdeltaoffset (electron) events and fewer \negdeltaoffset (hole) events. Specifically, during the \qty{1}{\second} illumination period,  $0.85 \pm{0.045}$ of events are \posdeltaoffset  jumps, while during the \qty{10}{\second} dark period $0.55 \pm{0.059}$ of events are \posdeltaoffset jumps. The 
preference for \posdeltaoffset during the illumination period is suggestive of a charge filtering process.
The bias in the sign of the trapped charge is not present for jumps that occurred in the dark, which is suggestive that these events are not due to charge carriers traveling through the substrate, but rather arising from charge that was previously trapped rearranging near the dots. One cause for this charge rearrangement could be that charge may sometimes become trapped in a local potential minimum, and can later move to a more energetically favorable location after some time due to thermal excitation or tunneling, resulting in the small fraction of jumps observed in the dark. We explore this possibility in Fig.~\ref{fig:fig3}(c), where we bin event times that a jump occurred with respect to when the laser was triggered. We find that the rate of jumps during the laser on period is elevated and uniform. As soon as the laser is turned off, we find that the jump rate does not abruptly go back to background levels, but takes some non-zero time to do so. We fit this using a simple exponential decay and extract a time constant of 0.9 seconds. We assume that these rearrangement events also occur while the laser is on, and attribute at least 20\% of \negdeltaoffset jumps measured while the laser is on due to charge rearrangement. We emphasize here that while we do record some events occurring during the dark period, the number of such events is inflated relative to those when the illumination is on due to the $10\times$ longer measurement period, and the vast majority of events are during the period that free charge carriers are actively being generated in the substrate by the laser.

We observe a peak in the experimental distribution for the bin centered at \qty{0.057}{\elementarycharge} that diverges from our simple model. It is unlikely this peak is the result of a single charge trapping site, as we find this peak value to be present across all of the measured dots. If it arose from a single charge trapping site, we would see a change in peak height as we changed dot combinations, yet changing combinations maintains the same peak value. It is also unlikely that this peak is caused by some selection bias from our jump fitting algorithm, as it is not duplicated on the other side of the distribution. We find that if we further separate the jump heights by when the laser was on versus off, the peak disappears for the dark distribution indicating that this is not due to charge rearrangement, but only occurs when free charges are propagating throughout the device. One cause of this divergence could be from the simple assumption we make that charge is equally likely to trap at any position at the semiconductor-oxide interface across the array despite varying gate voltages being applied. We hypothesize that the non-uniform distribution of electric fields or other effects could bias \cite{wolfe_control_2024, benson_individually_2026} the charge trapping locations and result in this observed peak.

\section{Discussion}
By operating in a regime where a small number of free charges can migrate through the host silicon substrate and trap at the semiconductor-oxide interface, we resolve individual \deltaoffset shifts. The majority of these events are due to single electrons trapping very close to the dots, consistent with the filtering process discussed above, and some charge rearrangement. We find that the measured \deltaoffset shifts reported here may be large enough to result in significant qubit miscalibrations, reducing gate fidelity, across several qubit modalities. For example, during the tune-up of exchange only qubits it is common to generate a mapping between applied voltage pulses and qubit rotations. It previously has been shown \cite{andrews_quantifying_2019} that the average Clifford error rate scales quadratically with miscalibrations in the rotation angle. Using the voltage to rotation angle mapping in Fig.~S1a from Ref.~\cite{andrews_quantifying_2019}, we estimate that shifting the entire calibration curve by \qty{2}{\milli\volt} (\qty{0.04}{\elementarycharge}) will result in a 5.7\% error in rotation angle for a single qubit. 

Simultaneous \deltaoffset shifts on neighboring dots will result in correlated errors and require each qubit to be retuned. Within the sensitivity of the work we report here, single charge trapping can affect quantum dots as far away from the trapping site as \SI{150}{\nano\meter} can be seen in both the experimental data and from the simulation in Fig.~\ref{fig:fig4}(a). We emphasize that this work primarily reveals the effects of single charge trapping. Ionizing radiation such as cosmic rays will generate many electron hole pairs \cite{vepsalainen_impact_2020, wilen_correlated_2021, li_cosmic-ray-induced_2025, harrington_synchronous_2025}. This may result in correlated errors across more than nearest neighbor qubits. An open question for Si/SiGe devices is understanding the susceptibility of these devices (i.e. the interaction cross section) to true ionizing radiation from background sources.

\section{Conclusion}

In conclusion, we have shown how charges generated in the substrate of Si/SiGe quantum dot devices can affect the operation of these devices. Using a laser aimed at the backside of the silicon substrate, we tune the rate of charge jumps into the single-to-few charge trapping regime. These results are consistent with the interpretation of charge trapping within a few hundred nanometers of the dots, likely at the semiconductor-oxide interface, and result in measurable offsets that are large enough to shift the gate voltages needed for proper qubit operation. We find that there is a preference in the sign of charge trapped close to the dots for this device: electrons are predominantly trapped. For closely spaced dots, both dots can simultaneously be affected by a single charge trapping event. These results help provide an understanding of one of the ways that Si/SiGe quantum devices would be impacted by environmental radiation, namely, through measurable shifts in the operating voltages that electrostatically define the qubits.

Note added: In the process of finalizing this work, we became aware of complementary results \cite{lou_highly_2026} utilizing a gamma source.

\begin{acknowledgments}
We thank Gabe Bernhardt for experimental assistance. This research was sponsored in part by by the Army Research Office (ARO) under Grant Numbers W911NF-22-1-0257 and W911NF-23-1-0110. We acknowledge support from Intel Corporation under Cooperative Agreement No. W911NF-22-2-0037 for providing the device studied here and for useful discussions including with Matthew Curry and Nathaniel Bishop. Equipment and setup for the feedback circuit was supported by the U.S. Department of Energy, Office of Science, National Quantum Information Science Research Centers as part of the Q-NEXT center. A.R.H. acknowledges support from the National Science Foundation Graduate Research Fellowship Program under Grant No.~2137424. We also thank HRL Laboratories, LLC for support for initial simulations of the effects of charge trapping. Any opinions, findings, and conclusions or recommendations expressed in this material are those of the author(s) and do not necessarily reflect the views of the National Science Foundation. The views and conclusions contained in this document are those of the authors and should not be interpreted as representing the official policies, either expressed or implied, of the Army Research Office (ARO), or the U.S. Government. The U.S. Government is authorized to reproduce and distribute reprints for Government purposes notwithstanding any copyright notation herein.
\end{acknowledgments}

\appendix

\section{Jump detection\label{DBSCAN}} 
\begin{figure}\includegraphics[]{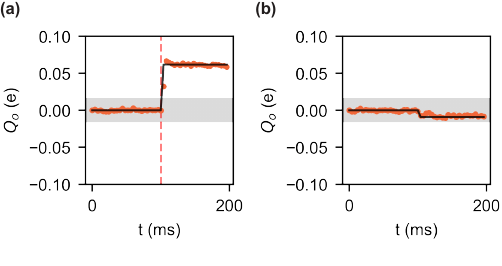}
\caption{\label{fig:sup_fig1} Examples of time for correction due to a jump on a dot from the feedback loop (colored points) for dot B1. In both, black lines indicate the "digitized" signal resulting from the clustering algorithm used to remove artifacts from the feedback loop signal (orange circles). (a) shows an example of a jump detected, with a red dashed line marking the jump time. (b) shows a jump that is below the minimum jump height required (gray region) to be accepted as a jump reliably across all data sets.}
\end{figure}

The tracked offset charge has a variable rise time arising from the feedback loop taking corrective steps based on the set proportional and integral gain values, and the slope of the Coulomb blockade peak, the latter of which changes in time. An example is shown in Fig.~\ref{fig:sup_fig1}(a). To detect when these changes occur, we implement a jump detection code based on the clustering algorithm DBSCAN \cite{ester_density-based_1996, pedregosa_scikit-learn_2011}. We optimize the clustering radius to favor clustering that is sequential and avoids joining steps together. We fix the core cluster size to 3 points and require that later identified clusters maintain the same value for at least
\qty{36}{\milli\second} to ensure stability of the shift. A weight factor is adjusted to "stretch" the timing data in order to bring the X and Y axis to a comparable scale for the clustering radius to perform optimally. The clustering radius that yields the lowest standard deviation between the experimental data and the clustered data is used for further analysis. Clustering in this manner results in a "digitized" signal that excludes regions where the feedback loop is in the process of performing a correction and only contains regions of stable offset. Examples of raw feedback loop signals and their corresponding digitized signals are shown in Fig.~\ref{fig:sup_fig1}.
\vspace{6pt}

\section{Timing allowance window determination}\label{timingwindow}
\begin{figure}[ht]
\centering
\includegraphics[]{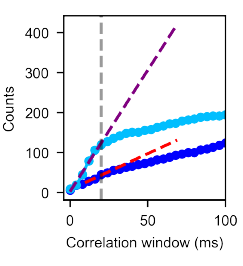}
\caption{\label{fig:sup_fig3} Timing window determination for correlated (dark blue) and cross-talk (light blue) events. As the window is expanded, the number of identified simultaneous events increases. Black dashed line denotes where the trend of each changes at \qty{20}{\milli\second}. Red (purple) dashed line denotes a fit to the first \qty{20}{\milli\second} for correlated (cross-talk) events. }
\end{figure}

We estimate what the error in event time-tagging is from our jump extraction by looking at how the rate of correlated and anti-correlated jumps changes while increasing the acceptance window for identifying two jumps as being coincident.  As shown in Fig.~\ref{fig:sup_fig3}, the count rate increases uniformly until about \qty{20}{\milli\second}, at which point the trend of the line changes slope in both the correlated and anti-correlated count. We choose \qty{20}{\milli\second} as the timing allowance window for identifying two events as coincident.

\section{Autocorrelation}\label{autocorrelation} 
\begin{figure}[ht]
\centering
\includegraphics[]{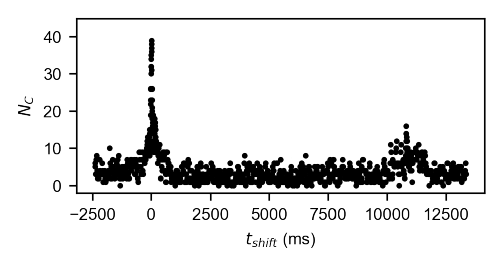}
\caption{\label{fig:sup_fig2} Autocorrelation between all pairs of dots that were simultaneously measured as a function of $t_{\text{shift}}$.}
\end{figure}

We verify that the simultaneous jumps observed are not due to random coincidence by performing an autocorrelation of our time series data, using the \qty{20}{\milli\second} window established above. We take the list of times that a jump was detected on one dot ($t_1$) and compare to the corresponding list of jump times for the second dot ($t_2$) and count the number of coincidences ($N_C$) within our allowance window. We then time shift the second dot jump times $t^\prime_2 = t_2 + t_{\text{shift}}$ and recount $N_C$. We observe a maximum in $N_C$ at $t_{\text{shift}} = 0$, indicating that the list of jump times for the two dots is strongly correlated for $t_{\text{shift}}= 0$. There is a background correlation rate corresponding to random coincidences, and this rate is elevated if $t_{\text{shift}}$ corresponds to the time between laser illuminations. In Fig.~\ref{fig:sup_fig2}, these regions are when $0 < t_{\text{shift}} < 1000$ms and $1100 \text{ms} < t_{\text{shift}} < 1200\text{ms}$.

\bibliography{references}

\end{document}